\documentclass[aps,prl,reprint,amsmath,amssymb,nofootinbib,floatfix,superscriptaddress]{revtex4-2}
\usepackage{graphicx,booktabs,times}
\usepackage[hidelinks]{hyperref}
\newcommand{\Om}{\Omega_X}
\newcommand{\Mo}{\Omega_{m0}}
\newcommand{\Xo}{\Omega_{X0}}
\newcommand{\A}{\mathcal A}
\newcommand{\R}{\mathcal R}
\newcommand{\dd}{\mathrm d}
\newcommand{\ee}{\epsilon}
\newcommand{\lcdm}{\ensuremath{\Lambda\mathrm{CDM}}}
\newcommand{\EB}{E_{\rm B}}
\newcommand{\aB}{a_{\rm B}}
\newcommand{\HB}{H_{\rm B}}

\hypersetup{
 pdftitle={Nonlocal Scalar Coherence as a Common Source of Inflation and Late-Time Acceleration},
 pdfauthor={Zhicheng He, Bo Wang, Youhua Xu}
}
\begin{document}
\lefthyphenmin=3\relax
\righthyphenmin=3\relax
\title{Nonlocal Scalar Coherence as a Common Source of Inflation and Late-Time Acceleration}

\author{Zhicheng He}
\email{zcho@ustc.edu.cn}
\affiliation{Department of Astronomy, University of Science and Technology of China, Hefei, Anhui 230026, China}
\affiliation{School of Astronomy and Space Science, University of Science and Technology of China, Hefei, Anhui 230026, China}

\author{Bo Wang}
\email{ymwangbo@ustc.edu.cn}
\affiliation{Department of Astronomy, University of Science and Technology of China, Hefei, Anhui 230026, China}
\affiliation{School of Astronomy and Space Science, University of Science and Technology of China, Hefei, Anhui 230026, China}

\author{Youhua Xu}
\affiliation{National Astronomical Observatories, Chinese Academy of Sciences, 20A Datun Road, Chaoyang District, Beijing 100101, China}
\begin{abstract}
The physical origin of primordial inflation and its possible connection to late-time cosmic acceleration remain fundamental open questions. We propose that the nonlocal coherence energy of a single ultralight scalar field can drive both epochs of accelerated expansion. The coherence energy density is proportional to the product of the scalar-field variance and the coherence volume. As the Hubble rate decreases, the growth of the coherence volume can trigger inflation. However, if the variance follows a single power law compatible with late-time acceleration, the coherence fraction must grow during decelerated expansion, obstructing the transition to a sustained radiation-dominated era. We use DESI DR2 baryon acoustic oscillation measurements and supernova distances to constrain the required departure from this power law. If deceleration persists from the end of inflation until the Universe cools to $1\,\mathrm{MeV}$, the variance at exit must exceed its late-time extrapolation by more than 57 orders of magnitude within the parameter ranges considered. In our phenomenological model, thermal dissipation grows more efficient relative to cosmic expansion and ends inflation by transferring coherence energy to radiation. Dissipation then weakens as the Universe cools further. In a calibrated solution, the negative pressure of the coherence component sustains inflation for $1.19$ $e$-folds after radiation overtakes coherence in energy density. Inflation ends when the radiation fraction reaches $69.2\%$. The surviving coherence energy subsequently drives late-time acceleration.
\end{abstract}
\maketitle

The Universe has undergone two distinct epochs of accelerated expansion, primordial inflation~\cite{Guth,Linde} and the present phase of cosmic acceleration~\cite{Riess,Perl}. Despite their vastly different energy scales, both epochs are characterized by a shrinking comoving Hubble radius. Whether they share a common physical origin remains a fundamental question in cosmology. A unified description must also account for the prolonged period of decelerated expansion that separates them.

In quintessential inflation, a single scalar field drives both epochs through distinct regions of its potential~\cite{PV,Akrami,Bettoni}. A central challenge is to end inflation and establish a radiation-dominated Universe while preserving a scalar component capable of driving cosmic acceleration billions of years later~\cite{KLS,Reheat,Instant,WQ}. Fluctuations generated in an ultralight spectator field during inflation can also contribute to dark energy at late times~\cite{Ringeval,Aoki,Glavan}. Cosmological length scales have also been explored in holographic descriptions of inflation and dark energy~\cite{Hol,Nojiri}.

A recently proposed extension of the stress--energy tensor assigns an additional gravitational contribution to spatially correlated fluctuations~\cite{He}. Applied to an ultralight scalar field, this framework yields a coherence energy density proportional to the product of the field variance and the coherence volume~\cite{HeDarkEnergy}. The competition between the growth of the coherence volume and the decay of the field variance can produce a single maximum in the dark-energy density. This result raises the possibility that the same mechanism could also drive primordial inflation.

Here we identify an obstacle to this unification. As the Hubble rate falls, the coherence volume grows and the critical density decreases. Both effects increase the coherence fraction at fixed field variance, favoring the onset of inflation but hindering its exit. For the expansion histories considered here, extrapolating the late-time power law backward also leaves too little coherence energy to drive inflation when observable modes exit the Hubble radius. We derive an exit condition, use late-time distances to bound the required departure from this law, and construct a background solution in which transient thermal dissipation ends inflation while preserving enough coherence energy to drive late-time acceleration.

\emph{Coherence as a gravitational source.---}
We work in units with $c=\hbar=1$ and denote the reduced Planck mass by $M_{\rm P}$. We assume a spatially flat, expanding Friedmann universe with $a_0=1$. For a coarse-grained scalar fluctuation $\delta\phi$ with variance $C_0(a)=\langle\delta\phi^2\rangle$, we write the equal-time covariance at physical separation $\ell$ as
\begin{equation}
 C(\ell,a)=\langle\delta\phi({\bf x})\delta\phi({\bf y})\rangle
 =C_0(a) f(\ell/\xi),\qquad f(0)=1 .
\end{equation}
We adapt the nonlocal prescription of Ref.~\cite{He} to a scalar field. We weight distinct spatial points by their squared correlation coefficient. For uniform variance, the resulting coherence energy density is
\begin{align}
 \rho_X&=\frac{\lambda}{2}\int \dd^3\ell\, C_0 f^2(\ell/\xi)
 =\A(a)\xi^3, \label{pair}\\
 \A&=\lambda I_f C_0,\qquad
 I_f=2\pi\int_0^\infty\dd u\,u^2 f^2(u).
\end{align}
The factor $1/2$ avoids double counting. For a canonical field, $\lambda>0$ has mass dimension five. We assume $I_f$ is finite. The nonlocal term $X$ vanishes when correlations between distinct points vanish. We treat the local scalar stress separately, assume it is negligible in the background (End Matter), and include no independent vacuum energy.

Following our study of dark-energy evolution~\cite{HeDarkEnergy}, we adopt the coherence length $\xi$ and reference amplitude $\A_{\rm ref}$ given by
\begin{equation}
 \xi=(H^2+\mu^2)^{-1/2},\quad
 \A_{\rm ref}=\A_0 a^{-\beta},\quad \beta\ge0 .
 \label{law}
\end{equation}
Here $\A_0=\A(1)$. The inverse limiting length $\mu$ equals the scalar mass if the limiting length is the reduced Compton wavelength. We first set $\A=\A_{\rm ref}$. With fixed $\lambda$ and $f$, this specifies the evolution of the variance. The equal-time covariance alone determines neither that evolution nor a covariant stress tensor.

\emph{Inflationary solution and its onset.---}
Write $N=\ln a$, $\ee=-\dd\ln H/\dd N$, $s=H^2/(H^2+\mu^2)$, and $q=s(H_0)$. Primes denote $\dd/\dd N$. In the limit $\Om\to1$ with negligible energy transfer, the reference law and the Friedmann equation give
\begin{equation}
 3M_{\rm P}^2 H^2(H^2+\mu^2)^{3/2}=\A_0 a^{-\beta},
 \qquad \ee=\frac{\beta}{2+3s}.
 \label{isolated}
\end{equation}
For $H\gg\mu$ the limiting solution is power-law inflation \cite{Lucchin}, $a\propto(t-t_0)^{5/\beta}$ for $0<\beta<5$, and de Sitter expansion for $\beta=0$. The limit $H\gg\mu$ removes the mass from this solution. It does not fix the amplitude needed for dominance.

For separately conserved radiation and matter the Friedmann equation has one positive root for $H^2$ at each $a$, since $\rho_X$ is nonincreasing in $H^2$. During radiation domination at $H\gg\mu$, $H\propto a^{-2}$ and $\rho_X/\rho_r\propto a^{10-\beta}$. For $\beta<10$ the coherence fraction can therefore grow from a small seed. The normalization fixes when the fraction becomes appreciable.

\emph{An obstruction to exit.---}
Define $\Om=\rho_X/(3M_{\rm P}^2H^2)$ and allow $\A$ to have a time-dependent slope $b=-\dd\ln\A/\dd N$. Differentiating Eq.~(\ref{pair}) gives
\begin{equation}
 (\ln\Om)'=(2+3s)\ee-b.
 \label{flow}
\end{equation}
This identity requires no continuity equation for $X$. The terms $2$ and $3s$ arise from the critical density and the coherence volume, respectively.

Today we take $b_0=\beta$ and assume negligible transfer to separately conserved matter and radiation. Differentiating the Friedmann equation gives
\begin{equation}
 \ee_0=\frac{3\Mo+4\Omega_{r0}+\beta\Xo}{2+3q\Xo}.
\end{equation}
Acceleration today implies the strict inequality
\begin{equation}
 \delta\equiv 2+3q-\beta >
 \frac{\Mo+2\Omega_{r0}}{\Xo}\equiv\eta .
 \label{delta}
\end{equation}
\begin{figure}[tp]
\centering
\includegraphics[width=\columnwidth]{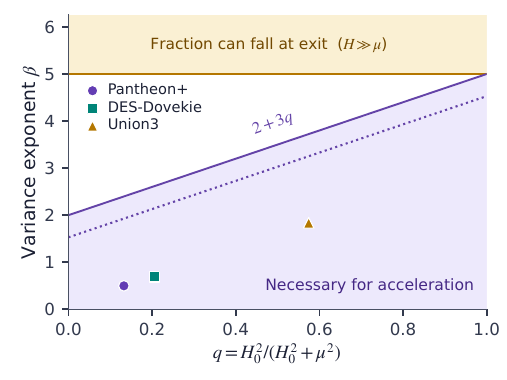}
\caption{Conditions for a single exponent. The violet region satisfies the necessary matter-independent bound $\beta<2+3q$ for acceleration today. The dotted line gives the stricter boundary for $\Mo=0.32$ and negligible radiation. Above the gold line the fraction can fall at $\ee=1$ in the high-$H$ limit. Symbols show the three late-distance fits in Table~\ref{tab}.}
\label{regions}
\end{figure}

At any earlier time with $H\ge H_0$ we have $s\ge q$. If the same exponent applies, then whenever $\ee\ge1$,
\begin{equation}
 (\ln\Om)'\ge\delta>\eta .
 \label{nog}
\end{equation}
Since $\Om\le1$, integration gives $\Delta N\le\ln(1/\Omega_{X,i})/\delta$ for a decelerating interval that starts with fraction $\Omega_{X,i}>0$. For $\Mo=0.32$ and $\Omega_{X,i}=1/2$, Eq.~(\ref{delta}) limits this interval to fewer than $1.48$ $e$-folds. Coherence cannot go from dominant to subdominant during such an interval, regardless of how the other components exchange energy.

The only mass-induced exit on the isolated branch for $\mu>0$ and $2<\beta<5$ would occur at
\begin{equation}
 H_{\rm exit}^{(\mu)}=\mu\sqrt{\frac{\beta-2}{5-\beta}} .
\end{equation}
Equation~(\ref{delta}) puts it below $H_0$. For $\beta\le2$ there is no finite exit on this branch. The finite range can therefore terminate acceleration in the future for some parameters, but it cannot end primordial inflation and also allow acceleration today (Fig.~\ref{regions}).

For a more general positive density $\rho_X=\A V(H)$, define $\gamma(H)=-\dd\ln V/\dd\ln H$. Replacing $3s$ and $3q$ in Eqs.~(\ref{flow})--(\ref{nog}) by $\gamma(H)$ and $\gamma(H_0)$, respectively, gives the same obstruction whenever $\gamma(H)\ge\gamma(H_0)>-2$ for $H\ge H_0$.

\emph{Coherence at Hubble crossing.---}
Coherence could lose most of its energy while $\ee<1$. To test this possibility, consider an observable comoving mode $k$ when it leaves the Hubble radius, $k=a_kH_k$ \cite{Liddle,Dai,Munoz,Planck}. Write $E=H/H_0$ and $K=aE$, with subscripts $k$, $e$, and $\mathrm B$ denoting crossing, the end of inflation, and a reference epoch in the radiation era. Define
\begin{equation}
 \R(a)=\frac{\A(a)}{\A_{\rm ref}(a)},\quad
 G(E)=E^{2-\beta}[1+q(E^2-1)]^{3/2}.
\end{equation}
The normalization at $a=1$ gives
\begin{equation}
 \R(a)=\frac{\Om(a)}{\Xo}\,K^\beta G(E) .
 \label{ratio}
\end{equation}
For $E\ge1$, $\dd\ln G/\dd\ln E=2+3s-\beta\ge\delta$, so $G(E)\ge E^\delta$. At crossing $K_k=k/H_0$. With $\R=1$ any mode $k\ge H_0$ obeys
\begin{equation}
 \Om(a_k)\le\Xo (H_0/k)^\beta E_k^{-\delta}
 \le \Xo E_k^{-\eta}.
 \label{cross}
\end{equation}
The last inequality is independent of $\mu$ and of the reheating history. For $\Mo=0.32$ and $E_k\ge3\times10^{17}$ it gives $\Om(a_k)<4.1\times10^{-9}$. Thus the reference law admits a formal inflationary solution for appropriate normalization but fails to supply the dominant source at crossing under these conditions.

\begin{figure*}[tp]
\centering
\includegraphics[width=\textwidth]{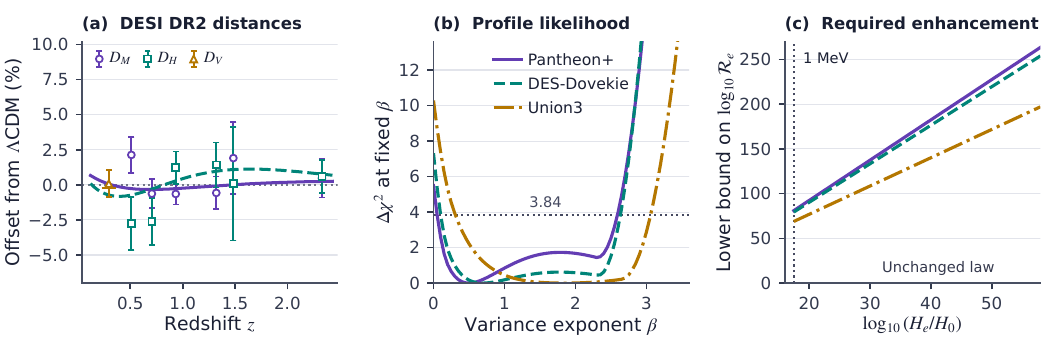}
\caption{Late-time distances and early coherence. (a) DESI DR2 distances relative to the flat \lcdm{} fit with DES-Dovekie. Error bars are marginal. Curves show the corresponding coherence fit for $D_M/r_d$ and $D_H/r_d$, and the short mark shows $D_V/r_d$. (b) At fixed $\beta$ we profile over $\Mo$ and $1/101\le q\le1$ for each supernova sample combined with DESI. The dotted line marks $\Delta\chi^2=3.84$. (c) Lower bounds on $\log_{10}\R_e$ for the three best fits at $H_e\gg\mu$, assuming $\Omega_{X,e}\ge1/2$ and deceleration to $1\,\mathrm{MeV}$. The horizontal line denotes the reference law.}
\label{figfit}
\end{figure*}

\emph{Bounds on the early amplitude.---}
We choose $T_{\rm B}=1\,\mathrm{MeV}$ \cite{BBN,Fields,Fixsen}, with $\HB=0.68\,\mathrm{s}^{-1}$ and $\aB=1.68\times10^{-10}$ (End Matter). The ratio $\R$ compares the actual and extrapolated amplitudes at the same scale factor. If $H_k\ge\HB$ and $\Om(a_k)\ge1/2$, then
\begin{equation}
 \R_k\ge\frac{(k/H_0)^\beta}{2\Xo}\, G(\EB).
 \label{pivot}
\end{equation}
If $\Omega_{X,e}\ge1/2$ at exit and $\ee\ge1$ from $e$ to B, then $K_e\ge K_{\rm B}=\aB\EB$ and $E_e\ge\EB$. It follows that
\begin{equation}
 \R_e\ge \frac{K_{\rm B}^\beta}{2\Xo}G(E_e)
 \ge \frac{\aB^\beta\EB^2[1+q(\EB^2-1)]^{3/2}}{2\Xo}.
 \label{end}
\end{equation}
For $\HB\gg\mu$, the first bound in Eq.~(\ref{end}) exceeds the second by a factor $\simeq(H_e/\HB)^{5-\beta}$. An intervening period of acceleration would require an independent estimate of $K_e$ in Eq.~(\ref{ratio}) but would leave Eq.~(\ref{pivot}) intact.

\begin{table}[tp]
\caption{DESI DR2 fits with each supernova sample. The upper rows give best fits. The last two rows give the minimum logarithmic bounds from Eqs.~(\ref{pivot}) and (\ref{end}) for accelerating models with $\Delta\chi^2\le3.84$ and $\mu\le10H_0$. The exit row uses the last expression in Eq.~(\ref{end}) for $\Omega_{X,e}\ge1/2$.}
\label{tab}
\begin{ruledtabular}
\begin{tabular}{lrrr}
 & Pantheon+ & DES-Dovekie & Union3\\
\hline
$\Mo$ & 0.318 & 0.322 & 0.332\\
$\beta$ & 0.499 & 0.694 & 1.839\\
$q$ & 0.133 & 0.206 & 0.574\\
$\ee_0$ & 0.570 & 0.594 & 0.706\\
$z_{\rm acc}$ & 0.714 & 0.734 & 0.762\\
$\chi^2_X$ & 1410.73 & 1638.06 & 28.61\\
$\chi^2_{\Lambda\rm CDM}$ & 1416.14 & 1645.28 & 38.81\\
\hline
$\log_{10}\R_k$ bound & 47.99 & 47.36 & 40.92\\
$\log_{10}\R_e$ bound & 61.92 & 61.51 & 57.35\\
\end{tabular}
\end{ruledtabular}
\end{table}

\emph{Late-distance test.---}
We fit the 13 DESI DR2 baryon acoustic oscillation (BAO) distances \cite{DESI} separately with Pantheon+ \cite{Pantheon}, the recalibrated DES-Dovekie sample \cite{DES,Dovekie,Vincenzi,Sanchez}, and Union3 \cite{Union}. With $u=1+z$ and negligible radiation over this redshift range, the expansion history satisfies
\begin{equation}
 E^2=\Mo u^3+\frac{(1-\Mo)u^\beta}{[1+q(E^2-1)]^{3/2}} .
 \label{late}
\end{equation}
We profile over the BAO scale $c/(H_0r_d)$ and the supernova intercept, leaving the sound horizon $r_d$ uncalibrated \cite{Heavens,Aubourg}. The distances alone determine neither $H_0$ nor the scalar mass. For the early bounds we adopt $H_0=70\,\mathrm{km\,s^{-1}\,Mpc^{-1}}$ and $k=0.05\,\mathrm{Mpc}^{-1}$, so $K_k=ck/H_0$.

All three best fits accelerate today (Table~\ref{tab}). Relative to flat \lcdm{}, $\chi^2$ falls by $5.41$, $7.22$, and $10.20$, respectively, with two additional shape parameters. The samples overlap and share the BAO data. These differences alone cannot establish a common origin of the two epochs.

We minimize each bound over accelerating models with $\mu\le10H_0$ and $\Delta\chi^2\le3.84$ relative to each best fit. We assign no confidence level to this cut. The minima occur at $q=1$ ($\mu=0$). At the best fits the logarithmic exit bounds are $81.06$, $79.44$, and $68.93$ (Fig.~\ref{figfit}). Profiling lowers the weakest bound to $57.35$. Widening the cut to $7.815$ lowers it to $55.54$. With the original cut and no assumption about dominance at exit, the weakest pivot bound is $40.92$. No primordial spectra enter these fits.

\emph{Requirements for exit.---}
Equation~(\ref{flow}) requires $b>(2+3s)\ee$ for $\Om$ to fall. At $H\gg\mu$, a nearly constant fraction during quasi-de Sitter expansion requires $b\simeq5\ee\ll1$. During deceleration the threshold is at least 5 in this limit and approaches 10 only as $\ee\to2$. Since acceleration today requires $b_0<2+3q-\eta$, the decay rate must rise and then fall in this scenario.

If $\mu$ is the scalar mass, the regular long-wavelength mode of a free minimally coupled field obeys $3H\dot{\delta\phi}\simeq-\mu^2\delta\phi$ in quasi-de Sitter space \cite{Star,Aoki}. For a fixed band of modes this gives $b\simeq2\mu^2/(3H^2)\ll1$. This estimate illustrates why mass alone is ineffective at high $H$, although it does not describe the full coarse-grained variance.

\begin{figure*}[tp]
\centering
\includegraphics[width=\textwidth]{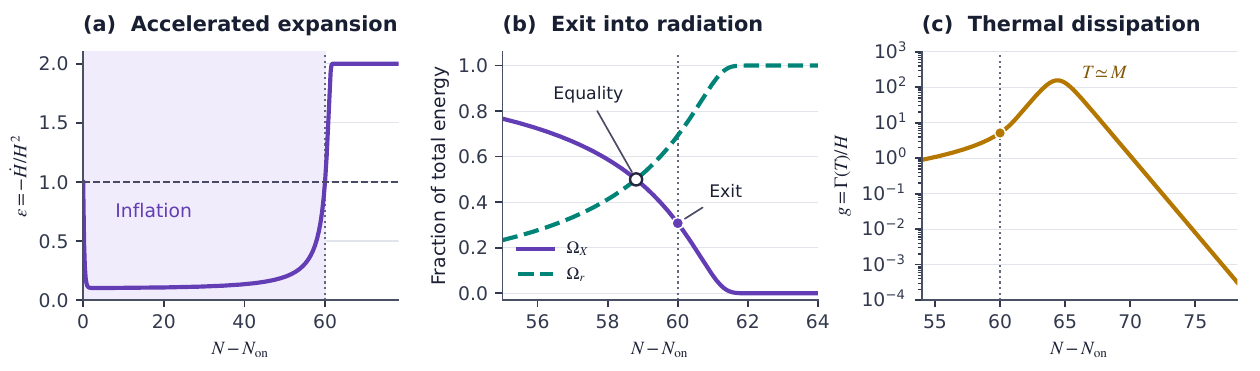}
\caption{Thermal exit. (a) The shaded interval has $\ee<1$. (b) Radiation overtakes coherence (open circle) $1.19$ $e$-folds before inflation ends (filled circle), when the radiation fraction is $0.692$. (c) The ratio $g=\Gamma/H$ continues to grow after exit, peaks near $T=M$, and then falls. Vertical dotted lines mark the end of inflation in each panel. The inflationary duration and present coherence density are calibration targets.}
\label{transfer}
\end{figure*}

\emph{An exit controlled by the radiation bath.---}
In warm inflation the temperature dependence of dissipation can determine whether inflation ends \cite{Berera,Moss,Das}. We consider energy transfer from coherence to a thermal bath at an effective rate $\Gamma(T)$. With $g=\Gamma/H$, we assume
\begin{equation}
 b=\beta+g,\qquad \rho_r'+4\rho_r=g\rho_X .
 \label{switch}
\end{equation}
We use the same $g$ for the extra logarithmic decay of $\A$ per $e$-fold and for the energy injected into radiation in units of $\rho_X$. Conservation then fixes $p_X/\rho_X=-1+\beta/3-s\ee$ (End Matter). For $H\gg\mu$ and negligible matter, Eqs.~(\ref{flow}) and (\ref{switch}) give, with $x=\Om$,
\begin{align}
 \ee&=\frac{4(1-x)+\beta x}{2+3x}, \nonumber\\
 x'&=x\left[\frac{2(10-\beta)(1-x)}{2+3x}-g\right].
 \label{trajectory}
\end{align}
At $x_c=2/(7-\beta)$ we have $\ee=1$ and $x'/x=5-\beta-g$. Inflation begins on an upward crossing with $g<5-\beta$ and ends on a downward crossing with $g>5-\beta$. A smooth $g(x)$ cannot give opposite signs at the same $x$. The temperature distinguishes the crossings because $T^4\propto H^2(1-x)$ at fixed relativistic degrees of freedom.

We can relax the half-density assumption in Eq.~(\ref{end}). For $\Omega_{X,e}\ge f_e>0$, both lower bounds in that equation acquire a factor $2f_e$. At $\ee=1$ with negligible matter, Eq.~(\ref{full}) gives
\[
 \Omega_{X,e}=\frac{2}{4+3s_e-\beta}\ge\frac27 ,
\]
since $s_e\le1$ and $\beta\ge0$ for a physical crossing. Thus the transfer prescription in Eq.~(\ref{switch}) allows a conservative factor $4/7$. Under the deceleration assumption of Eq.~(\ref{end}) and the cuts in Table~\ref{tab}, the weakest bound becomes $\log_{10}\R_e\gtrsim57.11$.

Interactions with the bath could weaken spatial correlations and transfer coherence energy to radiation. This process must become efficient relative to expansion and then subside to preserve a remnant. Its microscopic origin remains open.

Motivated by linear and cubic thermal friction laws in different warm inflation regimes \cite{Micro,Warm,Low}, we test the phenomenological interpolation
\begin{equation}
 \Gamma(T)=C_\Gamma\,\frac{T^3}{T^2+M^2}.
 \label{thermal}
\end{equation}
The cited models motivate the limiting powers of $T$ but do not derive this law for coherence energy. The dimensionless coupling $C_\Gamma$ sets the strength of dissipation. The thermal scale $M$ is distinct from $\mu$. In the radiation limit at fixed relativistic degrees of freedom, $g\propto T/(T^2+M^2)$, so dissipation becomes inefficient as the plasma cools below $M$. We integrate the coupled equations without imposing radiation domination.

For $M=10^9\,\mathrm{GeV}$ and the DESI--Pantheon+ best fit, we adjust $C_\Gamma$ and $H_{\rm on}$ to obtain 60 $e$-folds and the present coherence density (Fig.~\ref{transfer}). At the two crossings $g=0.034$ and $5.16$, respectively, on either side of $5-\beta\simeq4.50$.

Figure~\ref{transfer}(b) shows why radiation can overtake coherence before inflation ends. At equal densities, $\ee=(4+\beta)/7\simeq0.643$ and $p_X/\rho_X\simeq-1.48$. The negative contribution $\rho_X+3p_X$ therefore outweighs the radiation contribution $2\rho_r$ to $\rho_{\rm tot}+3p_{\rm tot}$, so $\ddot a>0$. The two contributions cancel $1.19$ $e$-folds later, when $\rho_r/\rho_X=(5-\beta)/2\simeq2.25$. Inflation then ends with $x_e=0.308$. One $e$-fold later radiation accounts for $92.2\%$ of the energy.

\emph{Conclusion.---}
Growth of the coherence volume can initiate inflation, yet the same mechanism obstructs exit for a single variance power law compatible with acceleration today. Late-time distances bound the required departure from this law. In our calibrated example, transient thermal dissipation ends inflation and leaves a source for late-time acceleration. A microscopic justification of the calibrated relic abundance and tests of perturbative stability remain open problems.

\emph{Acknowledgments.---}
Zhicheng He is supported by the National Natural Science Foundation of China (Grant Nos. 12633004, 12192220, and 12192221) and the National SKA Program of China (No. 2025SKA0130100). 
Bo Wang is supported by the National Key R\&D Program of China (2024YFC2207500), the National Natural Science Foundation of China (92476203), the 111 Project (B23042), and the USTC Tang Scholar program.

\onecolumngrid
\clearpage
\twocolumngrid
\section*{End Matter}

\emph{Conservation and transfer.---}
For $p_r=\rho_r/3$, the energy balance equations are
\begin{equation}
 \rho_X'+3(\rho_X+p_X)=-g\rho_X,\quad
 \rho_r'+4\rho_r=g\rho_X .
\end{equation}
Equation~(\ref{pair}) gives $\rho_X'/\rho_X=-b+3s\ee$. In the pressure, the explicit loss term cancels the $g$ in $b=\beta+g$. Including separately conserved dust gives
\begin{equation}
 (2+3s\Om)\ee=3\Omega_m+4\Omega_r+\beta\Om . \label{full}
\end{equation}
Dissipation affects $\ee$ through the energy fractions. Even when radiation dominates, $p_X$ can fall below $-\rho_X$. Assessing stability requires a covariant model for local stresses, the transfer four-vector and unequal-time correlations. The background equations alone do not determine the primordial scalar and tensor spectra.

\emph{Local-energy check.---}
For a differentiable field with a fixed comoving smoothing prescription and constant $\lambda I_f$, Cauchy--Schwarz applied to $\dot C_0=2\langle\delta\phi\,\dot{\delta\phi}\rangle$ gives a necessary condition for neglecting canonical local kinetic energy,
\begin{equation}
 \frac{\rho_{\rm kin}}{\rho_X}\ge
 \frac{b^2H^2(H^2+\mu^2)^{3/2}}{8\lambda I_f}.
\end{equation}
At onset the benchmark requires $\lambda I_f\gg3.22\times10^{38}\,\mathrm{GeV}^5$ for this lower bound to be small. This necessary condition does not establish that the kinetic or gradient energy is negligible. At fixed $H_0$, distances constrain $\lambda I_f C_0(1)$, leaving $\lambda I_f$ undetermined.

\emph{Thermal trajectory.---}
We assume an equilibrated bath with $g_*=g_{*s}=106.75$ throughout the high-temperature integration. Set $D=(\pi^2g_*/90)^{1/2}$. With $H\gg\mu$, we evolve
\begin{align}
 T &= (M_{\rm P}H/D)^{1/2}(1-x)^{1/4}, \nonumber\\
 (\ln H)'&=-\ee,\qquad (\ln x)'=5\ee-\beta-g .
\end{align}
For $g=0$ this yields $(20-2\beta)(N-N_{\rm on})=2\ln(x/x_c)-5\ln[(1-x)/(1-x_c)]$. A constant $g>10-\beta$ forces $x$ to fall for all $0<x<1$. The thermal model requires no prescribed activation time. At a turning point of $x$, $(\ln T)'=-\ee/2$, so
\begin{equation}
 (\ln g)'=\ee\left(1-\tfrac12\,\dd\ln\Gamma/\dd\ln T\right),\quad x'=0.
\end{equation}
For $T>M$ and $\ee>0$ this is positive, allowing a maximum of $x$. At $T<M$ it is negative, allowing a minimum.

We set $N=N_{\rm on}$ at the upward crossing of $x_c$ and integrate to $T_f=1\,\mathrm{TeV}$, where $x_f\ll1$ and $H_f\simeq DT_f^2/M_{\rm P}$. Matching to adiabatic expansion with negligible subsequent transfer gives the target
\begin{equation}
 x_f=\frac{\Xo a_f^{-\beta}}{E_f^2[1+q(E_f^2-1)]^{3/2}}
 \simeq 2.05\times 10^{-141}.
\end{equation}
We obtain $H_{\rm on}=9.80814\times10^7\,\mathrm{GeV}$, $C_\Gamma=4.42815\times10^{-7}$, and $T_e=5.08\times10^{10}\,\mathrm{GeV}$. Extending this solution backward by two $e$-folds gives $x=4.48\times10^{-9}$, consistent with an earlier radiation phase. The pivot leaves the Hubble radius $53.08$ $e$-folds before exit with $x_k=0.996$. At matching, $g_f=3.15\times10^{-4}$. We neglect residual loss below $T_f$. The integrated loss $\int_{N_{\rm on}}^{N_f}g\,\dd N/\ln10=222.46$ dex agrees with the change inferred from $xH^5a^\beta$. Of this loss, $213.68$ dex occur after exit. A microscopic theory must address inverse reactions, thermal masses and the survival of an ultralight mode.

\emph{Thermal reference.---}
At $1\,\mathrm{MeV}$ we use $g_*=g_{*s}=10.75$. With $T_0=2.7255\,\mathrm K$ and $g_{*s,0}=43/11$, $H=\sqrt{\pi^2g_*/90}\,T^2/M_{\rm P}$ and $a=(T_0/T)(g_{*s,0}/g_{*s})^{1/3}$ set the reference values. We use entropy conservation only after matching. We find $K_k=214.14$ and $K_{\rm B}\simeq5.04\times10^7$. For fixed $q$, $\beta$, fractions, $k$ and $T_{\rm B}$, the bounds scale as $H_0^{-5}$ when $\HB\gg\mu$. Increasing $H_0$ from 70 to 80 in the quoted units lowers both bounds by $0.29$ dex.

\emph{Distance likelihood.---}
We integrate $d(z)=\int_0^z\dd z'/E(z')$. For $D_M/r_d$, $D_H/r_d$ and $D_V/r_d$ we use $d$, $1/E$, or $(zd^2/E)^{1/3}$ times $c/(H_0r_d)$, respectively. We preserve the published order, including $D_H$ before $D_M$ at $z=2.33$. For supernovae we fit $5\log_{10}[(1+z_{\rm hel})d(z_{\rm HD})]$ plus an offset. We use 1590 Pantheon+ light curves with $z_{\rm HD}>0.01$, 1820 DES-Dovekie distances, and 22 Union3 nodes ($z_{\rm hel}=z_{\rm HD}$) with full covariances. The released DES-Dovekie inverse covariance includes both statistical and systematic errors. We preserve its ordering and add no further diagonal term. As a separate check, the original DES-SN5YR data (1829 distances, systematic covariance plus statistical variances) give a $\chi^2$ improvement of $13.51$ compared with $7.22$ after recalibration.

For data $y$, model $v+\alpha t$ and inverse covariance $W$, we use $\hat\alpha=t^{\rm T}W(y-v)/(t^{\rm T}Wt)$. For BAO, $v=0$ and $t$ is the prediction without the ruler factor. For supernovae $t$ is a vector of ones. We treat the two blocks as independent. The best-fit ruler factors are 30.07, 30.12 and 30.65 in Table~\ref{tab} order.

We search the ranges $0.01\le\Mo\le0.90$, $0\le\beta\le5$, $0\le q\le1$. The limit $q=\beta=0$ gives flat \lcdm{}. Restricting $q\ge1/101$ leaves the best fits unchanged to the precision shown. We solve Eq.~(\ref{late}) by Newton iteration on a 161-point grid in $\ln(1+z)$. Bracketed roots, 48-point Gaussian quadrature and direct covariance weighting reproduce the best-fit $\chi^2$ to $10^{-5}$. Checking the constrained minima along the upper-$\beta$ contour at 61 fixed $q$ values gives agreement within $0.01$ dex.

\end{document}